# Toward Intelligence-as-a-Resource in Physical AI: Definition, Metrics, and Framework

Ning Li, Xin Yuan, Quan Chen, Wenchao Xu, Song Guo, *Fellow*, *IEEE*, Haijun Zhang, *Fellow*, *IEEE*

***Abstract*—In physical AI systems, intelligence is delivered under dynamic resource, environmental, and task conditions. The intelligence a system can provide during operation is therefore not a fixed property of the deployed model. Current AI representation methods are important for efficient AI application, but they do not explicitly represent intelligence as a runtime resource that can be managed together with compute and energy. This paper proposes Intelligence-as-a-Resource (IaaR), a system-level abstraction for physical AI systems. For a given task, IaaR is the set of task-facing intelligence services that the system can feasibly deliver through its currently available execution actions under the observable operating state. Each service is described by reliability, end-to-end latency, and task-normalized cost, and is estimated from a communication-aware joint runtime state that links sensing, compute, communication, energy, and task demand. We outline an IaaR-oriented framework that connects runtime observation, intelligence estimation, and state exposure, and evaluate it in a closed-loop, image-driven mobile-agent simulation in which sensing, compute, energy, and connectivity conditions vary over time. We also delineate the challenges and research directions for IaaR.**

***Index Terms*—Edge Intelligence, Intelligence-as-a-Resource, Physical AI, Resource Management**

## I. INTRODUCTION

Artificial intelligence is increasingly being embedded in physical systems such as drones, mobile robots, autonomous vehicles, and intelligent IoT devices [1], [2]. In these systems, AI becomes part of an operational loop where the system senses the environment, interprets the situation, takes actions, and continues to operate under changing conditions. Intelligence therefore affects not only inference accuracy, but also how the system perceives, decides, and sustains its operation over time. A physical AI system must provide intelligence while its computation, energy, sensing quality, communication condition, and task environment are changing [2]-[4].

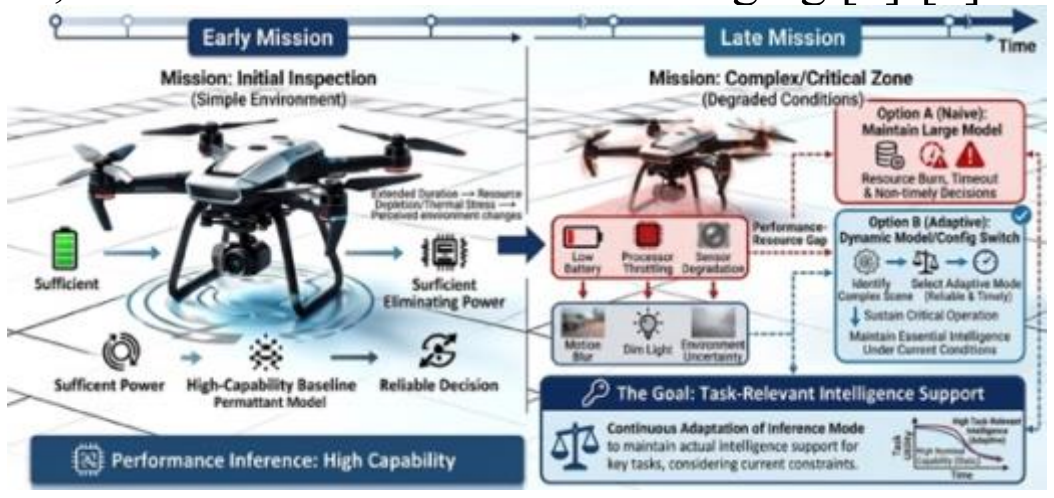

Fig.1. A simple example

For instance, as shown in Fig.1, consider a drone performing visual inspection during a long mission. At the beginning of the mission, the drone may have enough battery, sufficient onboard computing resources, and clear sensor input, and it can run a high-capability perception model. Later, the battery may drop, the processor may become thermally constrained, or the visual input may degrade. The deployed model remains the same, but the intelligence that the system can provide changes significantly. In such cases, the central concern is not only whether a model is accurate in general, but whether the system can provide sufficient intelligence in time and at an acceptable resource cost under current operating conditions.

This illustrates a limitation in the way AI systems are usually described. Computing cycles, memory, bandwidth, and energy are commonly treated as system resources that can be monitored, constrained, allocated, and managed. Intelligence, however, is often treated as a fixed property of the deployed model or as a result measured after execution. Metrics such as accuracy, latency, and energy consumption are widely used and are usually optimized through model selection, task offloading, compression, early-exit inference, or resource allocation [5]-[9].

However, this is not sufficient for physical AI. These metrics usually serve as optimization objectives, constraints, or service-level indicators for AI execution; they do not by themselves define intelligence as an explicit runtime resource that can be represented and managed as part of the system state. A system may know that its battery is low or its inference latency has increased, but it may not know whether the intelligence currently provided to the task is still sufficient. This limitation can lead to performance degradation, suboptimal adaptation, or even mission interruption in long-term tasks [2], [4]. The runtime system should therefore be able to represent what level of task-relevant intelligence is currently supportable, within what time window, and at what resource cost.

We observe that intelligence in physical AI has resource-like behavior [5]-[9]: it may become insufficient as the system state changes; it can be improved or degraded by changing execution modes, such as model selection, precision scaling, edge offloading, or early-exit inference; it consumes computation, memory, bandwidth, and energy; and it must be matched to task demand: a system does not always need the maximum possible intelligence, but intelligence that is sufficient for the task at an acceptable resource cost

Based on these observations, we use Intelligence-as-a-Resource (IaaR) to denote the task-facing intelligence services that a physical AI system can feasibly deliver under its current operating state. This definition concerns neither the intrinsic capability of a model considered in isolation nor a universal measure of intelligence. It concerns the system-supported supply available to a specified task after sensing, compute, communication, energy, and execution constraints are taken into account. Each feasible execution choice may provide a different combination of task reliability, end-to-end latency, and resource cost. IaaR exposes these alternatives as a runtime state interface so that middleware, schedulers, and control logic can determine whether current intelligence supply meets task demand. The contributions of this paper are as follows:

**First**, we define IaaR as a task-indexed, state-dependent supply of deliverable intelligence services. We distinguish this construct from intrinsic model capability and realized task outcome, represent each service through reliability, end-to-end latency, and task-normalized cost, and formalize IaaR as the set of service points feasible under the current operating state. This formulation avoids reducing intelligence to a universal scalar and provides a common interface for heterogeneous local and edge execution choices.

**Second**, we define a communication-aware joint runtime state that makes sensing, compute, communication, energy, and task demand explicit inputs to IaaR estimation. Communication is treated as a core state domain rather than an optional context variable: link availability and measurable network conditions determine whether an edge-assisted action is feasible and affect the reliability, end-to-end latency, and cost of the resulting intelligence service.

**Third**, we outline an IaaR-oriented system framework based on observation, estimation, and interface exposure, and we demonstrate the feasibility of this view through a proof-of-concept prototype that estimates and exposes IaaR-related runtime information under changing operating conditions.

## II. IaaR: Definition and Core Properties

### *A. Limitations of Conventional Intelligence Representations*

Existing paradigms describe different objects in the path from sensing to task execution. Model-centric evaluation reports output quality or task performance under a specified protocol. Quality of Information (QoI) characterizes properties of delivered information, such as accuracy, completeness, and timeliness, while Value of Information (VoI) evaluates how information changes decision utility [10], [11]. Goal-oriented and semantic communications determine what task-relevant information should be represented and transmitted under communication constraints [12]. These paradigms are essential for evaluating data, information, and communication effectiveness, but their primary object is not the runtime supply of executable intelligence services available to a physical AI task.

A second group of work changes how AI execution is provisioned. Adaptive inference, model switching, edge offloading, and joint resource optimization select a model, partition, execution path, or resource allocation to optimize a specified objective [5]-[9]. AI as a Service (AIaaS) provides models, APIs, or platforms as services. These approaches supply important control mechanisms and service-delivery models. However, their typical output is an action, allocation, service instance, or optimized performance point. They do not necessarily expose a task-indexed description of all intelligence-service points that remain feasible under the current system state.

The missing abstraction is therefore a runtime supply interface between profiling and control. A physical AI system needs to represent what task-relevant service it can currently deliver, whether that service satisfies the task deadline and reliability requirement, and what resource cost it entails. Such a representation should be reusable across models, execution paths, and optimization policies. IaaR is introduced for this role. It complements the paradigms above rather than replacing their metrics, communication mechanisms, or optimization algorithms.

### *B. Definition and Core Properties of IaaR*

We use the term intelligence in a deliberately operational and task-specific sense. Three objects must be distinguished. Intrinsic model capability describes what a model can achieve under a specified evaluation protocol. Realized task outcome records what happened after one execution, such as a correct detection, a successful plan, or a collision-free maneuver. Deliverable task-facing intelligence describes what the complete system can feasibly provide before a runtime decision, given the current sensing, compute, communication, energy, and task conditions. IaaR refers to the third object.

**Definition 1:** For a task $q$ at time $t$, IaaR is the set of task-facing intelligence services that the physical AI system can feasibly deliver through its currently available execution actions under the observable operating state.

This definition does not assign a universal scalar to intelligence. A task specifies what counts as a useful output and how reliability should be evaluated. For object detection, reliability may be estimated from task-specific detection performance under the observed sensing condition. For planning, it may be estimated from plan success or constraint satisfaction. The same model may therefore support different IaaR states for different tasks, and two execution modes may be incomparable because one is more reliable while the other is faster or less costly.

IaaR has three properties. First, it is task-referenced: its meaning and reliability measure are defined with respect to a task rather than a model label. Second, it is state-dependent: the feasible service supply changes when sensing quality, compute availability, communication, energy, or task urgency changes. Third, it is action-conditioned and exposable: model selection, precision scaling, early exit, offloading, and execution-path reconfiguration produce different feasible service points, which can be estimated and exposed to runtime components before an action is selected.

IaaR is therefore neither an optimizer nor a replacement for task metrics. Task metrics provide evidence for estimating service reliability; profilers estimate latency and cost; optimization and control mechanisms choose an execution action. IaaR organizes the resulting feasible service points as a common runtime interface. This separation allows the same exposed state to be consumed by different schedulers, middleware components, or control policies. Finally, IaaR is not an independent resource alongside computation, bandwidth, memory, and energy. It is a higher-level abstraction built upon them: the joint runtime state aggregates their conditions, and IaaR exposes their combined effect on the intelligence service currently deliverable to a task.

## III. Representing IaaR: From Metric Interface to System State

### *A. Metric Interface of IaaR*

Let $q$ denote the current task, $x(t)$ denotes the observable operating state at time $t$, and $a$ an execution action that is feasible under that state. An action may select a local model, an early exit, an inference precision, an offloading path, or another execution configuration. The task-facing intelligence service associated with $a$ is represented by

$$z_q(a,t) = F_q(a,x(t)) = [r_q(a,t), l_q(a,t), c_q(a,t)] \tag{1}$$

where $r_q(a,t)$ is the estimated task reliability, $l_q(a,t)$ is the end-to-end latency or age at delivery, and $c_q(a,t)$ is the task-normalized resource cost. The cost may retain separate compute, energy, and communication components when a scalar aggregation would hide a relevant constraint. These coordinates are not proposed as new performance metrics. Their role is to provide a minimal, task-facing interface through which heterogeneous execution choices can be compared.

IaaR is the feasible supply set of these service points:

$$I_q(t) = \{z_q(a,t) | a \in A(x(t))\} \tag{2}$$

where $A(x(t))$ contains the execution actions currently supported by the system. A task demand can then be stated as a minimum reliability, a maximum delivery latency, and an admissible resource budget. The current intelligence supply is sufficient if at least one point in $I_q(t)$ satisfies those requirements.

The set representation resolves an ambiguity of a single weighted score. A lightweight mode may reduce latency and cost while also reducing task reliability; a heavier or edge-assisted mode may move the service point in the opposite direction. IaaR exposes both alternatives and does not impose a universal ranking between them. An external scheduler or controller may select a point according to task urgency, safety requirements, and resource policy. Consequently, IaaR represents the state-dependent supply available to control, whereas an optimization method determines which feasible action to execute.

### *B. Communication-Aware Joint Runtime State*

The service points in $I_q(t)$ cannot be estimated from model profiles alone. They depend on the operating state that determines which execution actions are feasible and what service each action can deliver. For Physical AI, this state must include the sensing path that produces the input, the compute path that executes the model, the communication path used by remote execution, the energy available to sustain operation, and the current task demand. We therefore define the observable operating state as:

$$x(t) = [x^{sen}(t), x^{cmp}(t), x^{com}(t), x^{eng}(t), x^{task}(t)] \tag{3}$$

where $x^{sen}(t)$ describes sensing quality and environmental observability; $x^{cmp}(t)$ describes processor availability, accelerator load, memory pressure, and queueing; $x^{com}(t)$ describes path availability, achievable throughput, round-trip time, jitter, packet loss, and communication queueing; x^eng (t) describes remaining energy, power budget, and thermal constraints; and $x^{task}(t)$ describes the task deadline, required reliability, urgency, and safety constraints.

Communication affects IaaR in two steps. First, it changes the feasible action set $A(x(t))$. If no remote path is available, an edge-assisted action is excluded from the set. If the path remains available but is degraded, the action remains feasible while its service point changes. Second, communication affects all three coordinates of that point. Loss, retransmission, and stale delivery may reduce task reliability; encoding, uplink, queueing, remote execution, and return transmission contribute to end-to-end latency; and radio use, transmitted data, and remote execution contribute to task-normalized cost. A semantic communication mechanism may also alter the reliability-cost relation by changing what task-relevant information is transmitted. Task demand acts through the same mechanism: when the deadline or required reliability in $x^{task}(t)$ becomes more stringent, service points that previously satisfied the task demand cease to be sufficient even though they remain in the exposed supply set. The controller then re-selects among the remaining feasible points according to its policy, i.e., toward a lower-latency mode when the deadline tightens, or toward a higher-reliability mode when the reliability requirement tightens.

This treatment makes communication a constitutive part of intelligence supply rather than an external condition appended to an otherwise compute-energy state. It also preserves the applicability of IaaR to local-only systems. In that case, $x^{com}(t)$ reports that no remote path is available, and $A(x(t))$ contains only local actions. In a connected system, the same interface represents how wireless dynamics expand, shrink, or reshape the feasible intelligence-service supply. The state definition does not prescribe a communication optimizer; it provides the information that an offloading, semantic communication, or resource-allocation policy can consume.

### *C. Observation, Estimation, and Exposure*

The joint state in (3) is obtained through three functions: state observation, intelligence-service estimation, and state exposure. These functions form a measurement path from runtime telemetry to the feasible supply set $I_q(t)$; they do not assume that intelligence is directly reported by a model.

State observation collects time-stamped signals from five core domains. Sensing observations describe visibility, occlusion, signal quality, or other task-relevant input conditions. Compute observations include processor and accelerator utilization, memory pressure, execution queues, and thermal status. Communication observations use quantitative telemetry, including path availability, achievable throughput, round-trip time, jitter, packet loss, retransmission, and network queueing, rather than labels such as “good” or “poor.” Energy observations include remaining battery, power budget, and recent energy use. Task observations specify the current deadline, required reliability, urgency, and safety constraints. Current ground-truth labels and future task outcomes are not runtime state inputs.

Intelligence-service estimation maps the observable state and each feasible action to the service point defined in (1). Task-specific calibration or recent non-oracle evidence is used to estimate reliability. Local latency includes sensing, preprocessing, queueing, and inference. For an edge-assisted action, end-to-end latency additionally includes encoding, uplink transfer, communication queueing, remote execution, and return delivery. Cost accounts for the resources attributable to the task, retaining separate compute, energy, and communication components when needed. If connectivity is lost or a hard resource constraint is violated, the corresponding action is removed from the feasible set rather than assigned an artificially favorable score.

State exposure publishes the observable state $x(t)$ together with the estimated supply set $I_q(t)$, timestamps, and estimation confidence to middleware, schedulers, or control logic. Upper-layer components can then determine whether any feasible service point satisfies the task requirement and select an action according to their own policy. This separation keeps the interface independent of a specific wireless technology, model family, or scheduler while ensuring that communication conditions are explicitly represented wherever local-edge collaboration is used.

### *D. Distinction from Conventional Optimization and Related Paradigms*

Table I positions IaaR relative to the paradigms discussed above. IaaR does not claim that reliability, latency, or cost are new metrics. Its contribution is the system-level object formed from them: a task-indexed feasible supply set that is estimated under the current operating state and exposed before a runtime action is selected. QoI and VoI evaluate information quality or decision value; goal-oriented semantic communications design task-relevant information exchange; adaptive inference and joint optimization select execution actions; and AIaaS defines a service-delivery model. IaaR provides a state interface through which the service consequences of such mechanisms can be represented and queried.

Table I.

| Paradigm | Primary object | Main runtime question | Typical output | Relation to IaaR |
| --- | --- | --- | --- | --- |
| QoS/QoE and energy/resource management | Service performance and resource efficiency | Does a service meet quality, latency, or cost targets? | KPI, constraint, or resource allocation | Provides service and resource metrics used by IaaR estimators and policies |
| Quality/Value of Information (QoI/VoI) | Quality or decision value of delivered information | Is the information accurate, timely, complete, or useful for a decision? | Information-quality attributes or decision-utility value | Informs task-specific evidence and utility, but does not by itself expose executable intelligence-service supply |
| Goal-oriented and semantic communications | Task-relevant representation and transmission | What information should be encoded and transmitted for a communication goal? | Semantic representation, transmission policy, or task communication performance | Changes the feasible local/edge service points represented by IaaR |
| Adaptive inference, edge offloading, and joint optimization | Execution or resource-allocation decision | Which model, partition, path, or allocation should be selected? | Selected action or optimized operating point | Acts as a control mechanism that consumes and changes IaaR state |
| AI as a Service (AIaaS) | Model, API, platform, or hosted AI function | How is AI functionality provisioned to an application or user? | Service endpoint or service instance | Defines a delivery model; IaaR describes the state-dependent task service supportable through available instances |
| **Intelligence-as-a-Resource (IaaR)** | **Feasible task-facing intelligence-service supply** | **What reliability-latency-cost service points can the system deliver now?** | **Exposed, task-indexed feasible supply set** | **Runtime abstraction consumed by middleware, schedulers, and control logic** |

IaaR is complementary to optimization. Profiling and estimation map feasible execution actions to service points in $I_q(t)$, while an optimizer or controller chooses an action according to task requirements and system policy. After execution, observed outcomes update the estimates used for subsequent decisions. This separation allows different local models, edge paths, semantic communication mechanisms, or scheduling algorithms to expose their consequences through the same task-facing interface without requiring upper-layer components to depend on their internal implementation.

The additional capability enabled by this abstraction is runtime supply awareness. A task or scheduler can query whether a feasible service point currently meets its reliability, deadline, and budget requirements; compare heterogeneous execution paths in a common state space; and detect when a previously supportable service becomes infeasible as operating conditions change. These capabilities define the architectural scope of IaaR. They do not imply that IaaR replaces the underlying task metrics, communication protocols, or resource-allocation algorithms.

## IV. EXPERIMENTAL VALIDATION

### *A. Experimental Setup*

We evaluate whether the exposed IaaR state can support runtime mode selection in a custom closed-loop, image-driven mobile-agent simulation. Every 0.5 s, the simulator generates a 256×144 RGB observation. Heavy, Balanced, Light, and Edge-Assisted modes process the same clear/caution/stop task through pixel pipelines at different resolutions and execution paths. The resulting class becomes a maintain, slow, or stop command; bounded acceleration and braking then update speed, position, remaining energy, wireless distance, and the next observation. Ground truth is used only to generate the scene and score the completed step. No policy can access the current hazard class, prediction correctness, future link state, or future collision.

Table II.

| Element | Frozen setting | Evidence type |
| --- | --- | --- |
| Scope | Apple M4; custom Python mobile agent; no CARLA/robot | executed context |
| Loop | 0.5 s, 240 steps; RGB → clear/caution/stop → bounded motion | simulated; pixel output measured |
| Modes | Heavy 256×144; Balanced 128×72; Light 64×36; Edge 256×144 | same task/action set |
| Latency (ms) | Heavy/Balanced/Light/Edge: 92/56/24/31; Edge uploads 420 kbit | modeled |
| Energy (J/task) | 3.20/1.75/0.72/0.48; motion 0.25 J/step | modeled |
| Wireless | 3.5 GHz, 20 MHz, UMi LOS; mobility, 4-dB/10-m correlated shadowing, correlated fading | simulated/modeled |
| Blockage | steps 128–174; continuous 11–27 dB loss; throughput/RTT/jitter/loss derived from SNR | simulated/modeled |
| Policies | IaaR, IaaR-NoComm, Network-Greedy, Lyapunov-Inspired, four fixed | implemented |
| Seeds | calibration 1001–1006; evaluation 12 fixed seeds | executed; disjoint |
| Oracle boundary | no current truth, correctness, or future outcome in policy input | mechanically verified |
| Overhead | observation/estimation/selection/exposure time; payload bytes; process CPU/RSS | profiled/measured |

*Note: Measured denotes outputs or timing obtained from executed code; profiled denotes framework-path measurements; modeled denotes latency, energy, or communication quantities computed from declared models; simulated denotes generated sensing, mobility, hazards wireless propagation, and control outcomes.

The 120-s mission varies sensing quality, compute load, task urgency, remaining energy, and connectivity. These conditions are representative rather than exhaustive; other runtime conditions, such as thermal throttling or multi-task interference, can be incorporated through the same state representation and evaluated with the same protocol. The wireless process is simulated rather than measured. It uses a simplified 3GPP TR 38.901 UMi street-canyon LOS path-loss model at 3.5 GHz, terminal mobility, spatially correlated shadowing, correlated fluctuations, and a finite blockage interval.

A fixed model mapping produces modeled throughput, RTT, jitter, loss, and path availability. Table II lists the frozen modes, latency and energy models, wireless parameters, seeds, oracle boundary, and evidence types: pixel outputs, detector wall-clock time, and serialized exposure bytes are measured on the host; framework code paths are profiled; terminal/edge latency, wireless KPIs, and energy are modeled; RGB sensing, mobility, hazards, control outcomes, and wireless propagation are simulated. The Edge latency and Edge energy entries are modeled inputs, not measured end-to-end network latency or measured system-wide energy.

The comparison is organized at the controller layer. IaaR itself is not an offloading or resource-scheduling algorithm: it estimates and exposes the feasible task-facing intelligence-service supply, while a controller consumes that state and selects an execution mode. IaaR is the proof-of-concept controller; it ranks each feasible mode's reliability-latency-cost service point from the observable joint state and a held-out reliability profile. IaaR-NoComm retains this controller while replacing communication observations with fixed nominal values and is therefore an ablation, not an independent baseline. Network-Greedy selects Edge when path availability, throughput, loss, and modeled edge latency satisfy transparent thresholds, and otherwise selects a local mode from compute load, energy, and urgency. Lyapunov-Inspired maintains energy and deadline debts and combines them with static nominal capability in the same four-mode action space; it transfers the long-term constraint principle of Lyapunov-guided offloading but does not reproduce the DRL, multi-user allocation, or training procedure of LyDROO. Four fixed policies provide interpretable single-mode endpoints.

All eight policies use the same mission generator, action set, 12 evaluation seeds, 240 steps per seed, deadlines, and scoring rules. Six fixed seeds (1001-1006) calibrate the reliability profiles; 12 disjoint, pre-specified seeds (41, 73, 109, 151, 197, 233, 281, 337, 389, 443, 503, and 571) are used only for evaluation, producing 23,040 formal step records. We do not claim that the baselines exhaust state-of-the-art offloading or adaptive-inference algorithms, or that IaaR is a new optimal scheduler; the framework-level distinction is addressed in Section III and Table I.

## *B. Dynamic Comparison and Continuous Adaptation*

Fig. 2 and Table III show the aggregate tradeoffs. IaaR obtains 89.5 ± 1.8% valid-task ratio (VTR), 99.6% deadline-satisfaction ratio (DSR), a 4.1% dangerous-event miss rate, zero simulated collisions, 669.0 m mean progress, and 1.14 modeled J per valid task. Network-Greedy is less costly at 1.03 modeled J per valid task and remains close in VTR and DSR (88.6% and 98.8%), but switches more often (10.92 versus 7.25 times per mission). Lyapunov-Inspired obtains 83.3% VTR, 97.4% DSR, and 0.91 modeled J per valid task. Fixed-Balanced achieves 100.0% DSR, a 0.8% dangerous-event miss rate, 81.0% VTR, and 2.47 modeled J per valid task; Fixed-Light also attains 100.0% DSR and a 0.0% miss rate but only 13.5% VTR. Thus, no policy dominates every metric. Within this simulated proof of concept, IaaR represents one evaluated tradeoff, not universal superiority of one controller over every specialized scheduler.

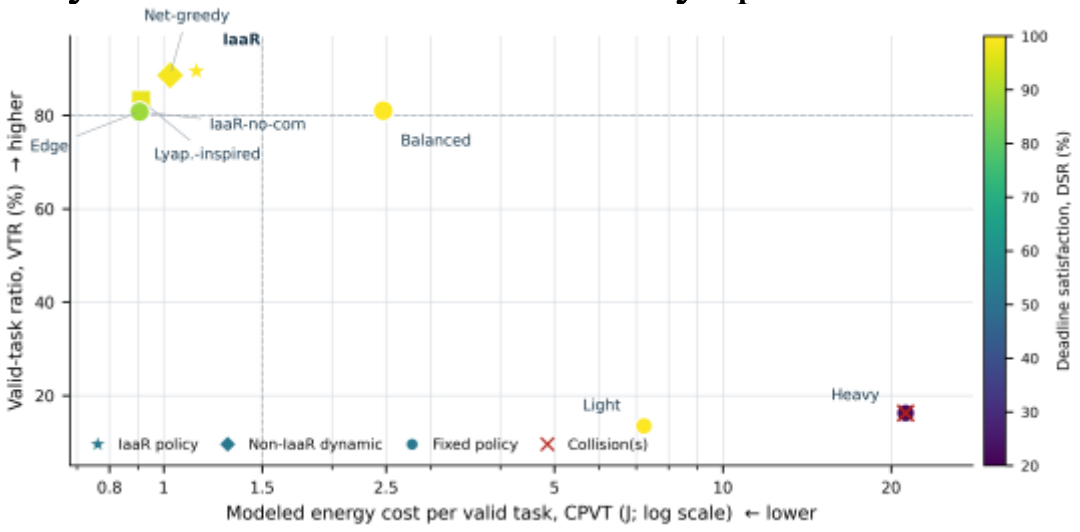

Fig.2. Aggregate closed-loop tradeoff across 12 held-out seeds

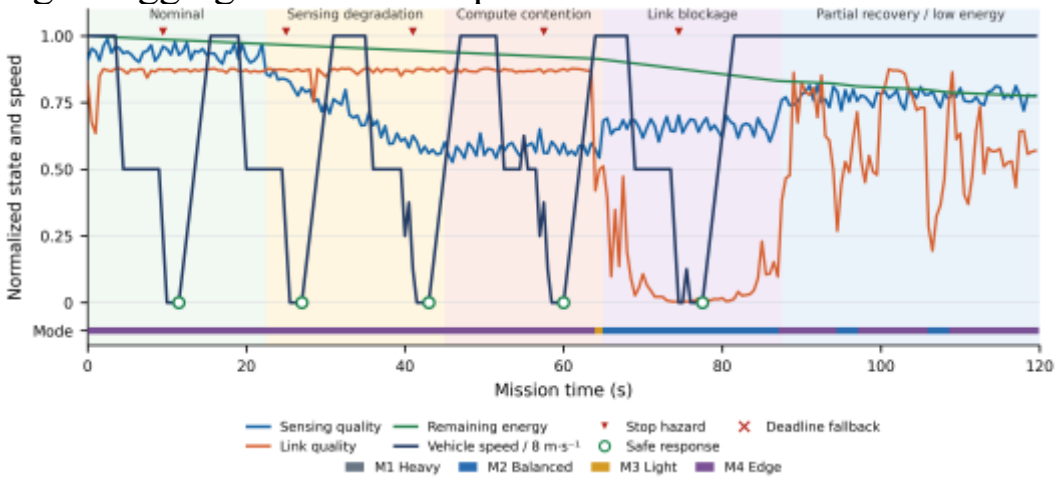

Fig.3. Continuous closed-loop adaptation during one 120-s held-out mission (seed 41)

Table III.

| Policy | VTR (%) | DSR (%) | Danger miss (%) | Coll. | Progress (m) | CPVT (J) | Mean/p95 (μs) |
| --- | --- | --- | --- | --- | --- | --- | --- |
| IaaR | 89.5 ± 1.8 | 99.6 | 4.1 | 0.00 | 669.0 | 1.14 | 29.2/32.8 |
| IaaR-NoComm | 80.8 ± 2.9 | 88.3 | 16.5 | 0.00 | 602.7 | 0.91 | 29.4/33.4 |
| Network-Greedy | 88.6 ± 2.1 | 98.8 | 4.9 | 0.00 | 664.2 | 1.03 | 18.5/20.6 |
| Lyapunov-Inspired | 83.3 ± 2.9 | 97.4 | 5.7 | 0.00 | 599.8 | 0.91 | 21.2/23.6 |
| Fixed-Heavy | 16.3 ± 0.8 | 21.6 | 95.2 | 3.00 | 307.5 | 21.23 | 17.2/19.7 |
| Fixed-Balanced | 81.0 ± 1.9 | 100.0 | 0.8 | 0.00 | 673.7 | 2.47 | 17.1/19.1 |
| Fixed-Light | 13.5 ± 1.2 | 100.0 | 0.0 | 0.00 | 119.5 | 7.23 | 17.3/19.5 |
| Fixed-Edge | 80.8 ± 2.9 | 88.3 | 16.5 | 0.00 | 602.7 | 0.91 | 17.3/19.4 |

*Note: Values are means over 12 fixed evaluation seeds. VTR is shown as mean ± standard deviation. DSR is the deadline-satisfaction ratio; CPVT is modeled energy per valid task; framework time is profiled. The results demonstrate tradeoffs rather than universal superiority.

Fig. 3 then aligns the observable state, selected mode, fallback, and safety response over one 120-s held-out mission (seed 41). IaaR initially uses Edge, leaves it when the blockage changes edge feasibility at 64.0 s, uses local modes through the severe interval, and returns at 87.5 s. Later choices follow correlated link variation and increasing base-station distance. Across the 12 missions, Edge and Balanced account for 76.8% and 22.8% of IaaR steps, respectively, with the remaining 0.4% on the other local modes, and IaaR performs 7.25 switches per mission. The selection path uses observations and held-out profiles rather than current simulator truth.

The communication ablation in Tabel III also changes the closed-loop result. IaaR-NoComm obtains 80.8% VTR, 88.3% DSR, and a 16.5% dangerous-event miss rate, compared with 89.5%, 99.6%, and 4.1% for IaaR. Because the ablation masks only communication observations while retaining the selector structure, the gap shows that in this scenario; it does not establish a general causal effect outside the simulated model. IaaR-NoComm degenerates to Fixed-Edge behavior in this scenario because all non-Edge selections in IaaR-Adaptive are communication-triggered and the nominal communication-state ablation selects Edge at every evaluated step; their framework times differ because IaaR-NoComm retains the full estimation and selection path. This also proves the conclusion that the communication state materially affects feasible intelligence supply.

## *C. Framework Overhead and Reproducibility*

Table II defines the profiling fields, evidence types, and frozen reproduction settings, while the final column of Table III reports the mean and per-run p95 framework time for each policy. We profile the framework at each step. The observation interval covers construction of the current sensing, compute, communication, energy, and task state; estimation covers the four candidate service points; selection covers ranking and hysteresis; exposure covers compact JSON serialization. Their sum is reported as framework wall-clock time. For the IaaR row in Table III, the mean observation, estimation, selection, and exposure times are 13.0, 4.4, 1.0, and 10.8 μs, respectively, giving the reported 29.2 μs per step. The mean of the 12 per-run 95th percentiles is 32.8 μs, and the serialized exposure averages 1,028 bytes. These timings profile the executed Python paths on the host; they are not a hardware-independent latency guarantee.

The overhead column in Table III should be interpreted as code-path profiling rather than isolated system utilization. For resource context, the full 8-policy evaluation matrix consumed 35.02 s of process CPU time and reached a process-wide peak RSS of 132,431,872 bytes on macOS. These values include simulation, pixel processing, and all policy paths. They are not isolated IaaR CPU utilization or incremental memory measurements. Additional framework power draw was not measured, and the reported task and motion energy and cost-per-valid-task values remain modeled. We therefore do not claim measured framework energy overhead.

The reproduction settings summarized in Table II are complemented by the following software and aggregation details. The simulation run used a 10-core Apple M4 Mac mini with 16 GB memory and macOS 26.2, Python 3.10.11, NumPy 2.2.6, Pillow 12.2.0, and Matplotlib 3.10.9. The released configuration fixes the four mode parameters, 0.5-s loop, 240 steps, wireless process, blockage interval, controller thresholds, policy parameters, calibration seeds, and evaluation seeds. Per-seed metrics are computed first; Table III reports means across 12 seeds.

Reproduction starts from the frozen configuration and code hashes, rebuilds calibration only from seeds 1001-1006, runs all eight policies on the 12 evaluation seeds, and verifies the 23,040-record count, seed disjointness, and three prohibited oracle-use fields. The result metadata stores configuration, trace, and aggregate SHA-256 hashes. A second full run with the same configuration reproduces all deterministic outcome metrics with maximum absolute difference zero; wall-clock profiling is intentionally excluded from deterministic equality. The verification script also checks figure readability and source-directory hashes.

This remains a single-node/single-edge proof-of-concept simulation. It is not CARLA, a physical-robot deployment, a measured wireless trial, an isolated power study, or multi-node contention validation. These boundaries limit external performance claims but do not change the reproducible comparison within the frozen experiment. Future work will build an IaaR-native scheduler with an explicit objective, state space, and action space. The new scheduler and adapted state-of-the-art schedulers will then be compared on top of the same IaaR layer: all methods will consume the same exposed state, operate over the same action interface, and use matched objectives, constraints, workloads, and traces. This design will isolate scheduling-algorithm performance from the effect of the resource abstraction.

## V. Challenges, Scope, and Research Directions

IaaR provides a task-facing abstraction of the intelligence-service supply that a physical AI system can support under its current operating state. The present framework observes, estimates, and exposes that supply; it does not prescribe a particular offloading or resource-scheduling algorithm. The current prototype tests this separation in a perception-oriented, single-task-node/single-edge simulation. Extending the abstraction to shared networks and more complex intelligent services raises the following research questions.

### *A. Feasible Operating Regions under Coupled Communication and Resource Constraints*

A central research direction is to characterize the feasible IaaR operating region under coupled sensing, compute, communication, energy, and task constraints. The supply set may shrink because local compute becomes unavailable, energy falls below a sustainable level, sensing quality degrades, or a wireless path experiences mobility-induced loss, fading, blockage, queueing, or contention. In particular, an edge-assisted service point may move outside the task deadline or disappear from the feasible set even when remote compute remains available.

Future work should establish conditions under which a required intelligence service can be sustained and identify when degradation or local fallback becomes unavoidable. Such analysis should connect wireless channel and traffic states to task reliability, information freshness, communication and compute cost, and the evolution of the physical system. Over a long mission, an intelligence-service choice also changes energy use and physical action; the resulting action changes environmental exposure and the state from which later intelligence is supplied. Feasible-region analysis should therefore support proactive degradation, recovery, and long-horizon regulation rather than only one-step mode selection. Its purpose is not to replace communication scheduling or control theory, but to provide a task-facing operating region that these mechanisms can use when coordinating local and edge intelligence over time.

### *B. Multi-Node IaaR Coordination and Scalability*

A multi-node deployment requires a clear separation between intelligence-supply exposure and shared-resource control. Each task node can estimate and expose a task-indexed IaaR supply: feasible local or edge-assisted service points, their timestamps and confidence, and the sensing, compute, communication, energy, and task conditions used to estimate them. A shared scheduler can consume these exposed states together with network-wide telemetry. The scheduler, not the IaaR interface, is responsible for admission, node-edge association, spectrum and airtime allocation, edge-GPU and queue allocation, congestion control, and fairness across tasks. This separation allows different schedulers to use a common description of what each node can currently obtain without presenting IaaR itself as a scheduling algorithm.

Contention couples the supplies reported by different nodes. Admitting one high-capability edge request may increase queueing delay, reduce the bandwidth available to other nodes, or make their previously feasible service points infeasible. Consequently, exposed states need a validity time, estimation confidence, and a way to report resource dependencies. A scheduler must handle stale or uncertain state and may need to re-estimate supply after an admission or allocation decision. The resulting signaling and estimation overhead is part of the scalability problem rather than a negligible implementation detail.

Several coordination mechanisms are plausible but remain open research directions. Hierarchical designs could aggregate per-node supply summaries at an edge cluster and escalate only cross-cluster conflicts. Distributed coordination could reduce dependence on a global controller, while game-theoretic or market-based mechanisms could represent strategic competition for spectrum and accelerators. Their usefulness must be evaluated against convergence time, signaling load, decision staleness, fairness, and failure recovery. The current single-node experiment does not validate any of these mechanisms or establish multi-node scalability.

### *C. IaaR for Foundation Models and Agentic Physical AI*

Multimodal foundation models, embodied models, and agentic systems expand the set of task-facing services that an IaaR interface may describe, but they do not justify a universal intelligence score. Reliability must remain task-specific, and the service point must refer to an executable capability under the current state. For perception, reliability may describe whether a multimodal model correctly detects a blocked route or recognizes a manipulation target before the observation becomes stale. For multi-step reasoning, it may describe the probability that a sequence of intermediate decisions satisfies task constraints, together with the latency and cost of the reasoning budget. For long-horizon planning and replanning, relevant outcomes include plan completion, constraint violations, recovery after an unexpected obstacle, and the cost and delay of revising the plan.

Tool use and collaboration introduce additional dependencies. A tool-using agent may require a map service, code executor, database, actuator API, or remote model; tool availability, permission, response latency, and failure behavior can add or remove feasible actions and reshape their service points. For multi-agent collaboration, a service may be defined by team task success, role coverage, coordination delay, and communication cost rather than by one agent's output alone. A search agent, navigation agent, and safety monitor may collectively provide a feasible service only when their roles, communication links, shared context, and recovery protocol are all available.

The operating state must therefore expand with the task. Model scale can change capability, memory pressure, accelerator demand, and communication volume. Reasoning depth changes both solution reliability and deadline risk. Context length and long-term memory freshness affect whether earlier observations and commitments remain valid. Tool availability changes the feasible action set. Plan horizon changes cumulative uncertainty and the need for replanning. Agent roles and inter-agent communication change both coordination capability and resource contention. These variables should condition task-specific service estimates; they should not be collapsed into a context-free scalar. The reliability, timeliness, and cost coordinates remain a service interface, while task benchmarks define what successful perception, reasoning, planning, tool use, or collaboration means.

### *D. Evidence Boundary and Validation Roadmap*

The current prototype validates only a perception-oriented, single-task-node/single-edge case in a custom closed-loop, image-driven mobile-agent simulation. It is not a multimodal-foundation-model benchmark, an agentic planning experiment, a multi-agent system, a physical-robot deployment, or a multi-node contention study. Its evidence is limited to showing that a communication-aware IaaR supply state can be estimated and consumed by a proof-of-concept controller during the specified continuous mission. It does not show that the current reliability, timeliness, and cost instantiation has already characterized reasoning, planning, memory, tool use, or collaboration.

A staged validation program can test the broader scope without changing this evidence boundary. First, task suites should expose perception, multi-step reasoning, long-horizon planning and replanning, tool use, and collaborative tasks through a common IaaR interface, while retaining task-specific success and safety criteria. Second, long-horizon traces should vary model scale, reasoning budget, memory freshness, tool availability, communication, compute, and energy, and should record coordination cost and recovery from stale context, tool failure, node loss, and plan invalidation. Third, multi-node experiments should share wireless and edge-compute resources and measure admission outcomes, queueing, fairness, signaling overhead, state staleness, convergence, and recovery.

Future scheduling comparisons should keep the abstraction fixed. An IaaR-native scheduler and adapted state-of-the-art schedulers should consume the same exposed state, use the same action interface, and operate under matched objectives, constraints, workloads, and traces. This design compares scheduling logic rather than allowing one method to benefit from richer state or a different workload. It also makes failures attributable: estimation error belongs to the IaaR observation-estimation-exposure path, whereas admission, allocation, and fairness decisions belong to the scheduler. These steps are a validation roadmap, not results claimed by the present prototype.

## ACKNOWLEDGMENT

This work is supported by fundings from NSFC (no. 62171156, 62101159), NSF of Shandong (no.ZR2021MF055), and also supported by Hong Kong RGC Areas of Excellence Scheme (AoE/E-601/22-R), Research Impact Fund (No. R5060-19, No. R5034-18), General Research Fund (No. 152203/20E, 152244/21E, 152169/22E, 152228/23E)..